\documentclass[final,5p,times,twocolumn,authoryear]{elsarticle}

\usepackage{amssymb}
\usepackage{amsmath}
\usepackage{url}
\usepackage{float}
\usepackage{xcolor}
\newcommand{\kms}{\ensuremath{\mathrm{km\,s^{-1}}}}
\DeclareUnicodeCharacter{2212}{\ensuremath{-}}

\journal{New Astronomy}

\begin{document}

\begin{frontmatter}

\title{Modelling the multitransition periodic flaring in G323.46-0.08 using the Maxwell--Bloch framework}

\author[uwo]{Ningyan Fang\corref{cor1}}
\ead{nfang6@uwo.ca}
\author[mac]{Toktam Rashidi}
\author[xao,ucas,out,HartRAO]{G. C. MacLeod}
\author[uwo,mac]{Vahid Anari}
\author[uwo]{Martin Houde}
\author[mac]{Fereshteh Rajabi}

\cortext[cor1]{Corresponding author}

\affiliation[uwo]{
    organization={Department of Physics and Astronomy, The University of Western Ontario},
    addressline={1151 Richmond Street},
    city={London},
    postcode={N6A 3K7},
    state={Ontario},
    country={Canada}
}

\affiliation[mac]{
    organization={Department of Physics and Astronomy, McMaster University},
    addressline={1280 Main Street West},
    city={Hamilton},
    postcode={L8S 4M1},
    state={Ontario},
    country={Canada}
}

\affiliation[xao]{
    organization={State Key Laboratory of Radio Astronomy and Technology, Xinjiang Astronomical Observatory, Chinese Academy of Sciences},
    addressline={150 Science 1-Street},
    city={Urumqi},
    state={Xinjiang},
    postcode={830011},
    country={China}
}

\affiliation[ucas]{
    organization={University of Chinese Academy of Sciences},
    city={Beijing},
    postcode={100080},
    country={China}
}

\affiliation[out]{
    organization={The Open University of Tanzania},
    addressline={P.O. Box 23409},
    city={Dar-Es-Salaam},
    country={Tanzania}
}

\affiliation[HartRAO]{
    organization={Hartebeesthoek Radio Astronomy Observatory},
    addressline={PO Box 443},
    city={Krugersdorp},
    postcode={1741},
    country={South Africa}
}

\begin{abstract}
We model the previously reported synchronized periodic flaring of the 6.7~GHz methanol and 6.035~GHz hydroxyl (OH) transitions in G323.46--0.08 using the one-dimensional Maxwell--Bloch framework. The Class II 6.7~GHz methanol flaring is confirmed to be associated with the accretion burst that occurred at the same time in the massive young stellar object (MYSO) G323.46--0.08, with its baseline following the decaying infrared  (IR) light curve. Conversely, the 6.035~GHz hydroxyl flaring exhibits an increasing baseline. We use previously reported periodicity (92.0--93.7~d) to reproduce the flare profiles driven by a periodic excitation pump superposed on a slow-varying pump to match the baselines. We 
then apply coherence diagnostics to locate the fitted responses on the continuum between the quasi-steady maser and fast-transient superradiance limits. Both the methanol and OH solutions lie close to the maser limit.
\end{abstract}


\end{frontmatter}

\section{Introduction}
\label{sec: introduction}

G323.46--0.08 (hereafter G323; also known as IRAS 15254-5621) is a massive star-forming region located at a kinematic distance of approximately 4.2~kpc \citep{Wolf2024}. A variety of maser transitions have been detected from this source, including the 22~GHz water \citep{Caswell1989}, 1665 MHz and 1667~MHz ground state hydroxyl \citep{Caswell1987,Cohen1988}, as well as 6.7~GHz and 12.2~GHz methanol \citep{MacLeod1992,Kemball1988,Caswell1995}.

Periodic Class II 6.7~GHz methanol flaring in G323, with a period of $\sim93.5$~d, was first reported by \citet{Proven-Adzri2019}. In the velocity channel $v_\mathrm{lsr}=-69.35$~\kms, the peak flux density reached $\sim500$~Jy in 2015 but declined by a factor of $\sim200$ by 2019. It was suggested that G323 experienced an accretion event similar to several other MYSOs such as S255-NIRS3 and NGC 6334I. Subsequent monitoring revealed that the excited-state 6.031~GHz and 6.035~GHz OH transitions exhibit similar periodicity and vary contemporaneously with the 6.7 GHz methanol flaring, with the left- and right-circularly polarized lines peaking at different velocities, possibly due to the Zeeman effect \citep{Macleod2021}. This marked the first reported periodic flaring in excited-state OH transitions. Furthermore, periodic flaring was also detected in the ground-state 1665~MHz OH transition and in the 12.2~GHz methanol transition. \citet{Wolf2024} later confirmed the accretion burst from G323 using archival IR data and SOFIA/HAWC+ observations, making it one of the few known accretion bursts from MYSOs besides S255-NIRS3 \citep{CarattiOGaratti2017}, NGC 6334I \citep{Hunter2017}, and G358.93$-$0.03 \citep{MacLeod2019,Burns2020,Stecklum2021}.

Several sources exhibit correlated multi-transition flaring with measurable inter-transition delays. \citet{Goedhart2019} reported periodic flaring in the 6.7~GHz and 12.2~GHz methanol lines as well as the 1665~MHz and 1667~MHz OH lines in G9.62+0.20E. \citet{Araya2010} discovered the correlated variability between the quasi-periodic 6~cm formaldehyde and 6.7~GHz methanol lines in IRAS 18566+0408. \citet{Szymczak2016} reported alternating flares of 6.7~GHz methanol and 22~GHz water lines with a period of 34.4\,d in G107.298+5.639. \citet{Seidu2022} found periodic variability in 6.7~GHz methanol and 1665~MHz and 1667~MHz OH lines with similar profiles in G339.62−0.12. In addition to these sources, G323 provides another example in which the Maxwell--Bloch framework, encompassing both the superradiance and 
maser regimes, can be tested \citep{Rajabi2020}.

Dicke's superradiance has recently been proposed as a radiation mechanism for flaring events in maser-hosting regions \citep{Rajabi2016,Rajabi2017,Rajabi2020}. It has been applied to 6.7~GHz methanol and 22~GHz water flares in star-forming regions \citep{Rajabi2017,Rajabi2019}, as well as to 1612~MHz OH flares in the circumstellar envelopes of evolved stars \citep{Rajabi2016}. The Maxwell--Bloch framework has subsequently been used to model periodic flaring in G9.62+0.20E \citep{Rajabi2023,Rashidi2026} and G22.356+0.066 
\citep{Rashidi2025}, as well as non-periodic flaring with complex morphology in G358.93$-$0.03 \citep{Fang2027}. Here, we apply this framework to the periodic 6.7~GHz methanol and excited-state 6.035~GHz OH flares in G323, adopting the synchronization between the two transitions reported by \citet{Macleod2021}.

This paper is structured as follows. In Section \ref{sec:model}, we briefly review the Maxwell--Bloch 
framework and describe the model setup adopted in this work. Section \ref{sec:data} describes the observational data obtained with the 26-m telescope of the Hartebeesthoek Radio Astronomy Observatory (HartRAO). In Section \ref{sec:results}, we present and discuss the modelling results of selected velocity channels of methanol and OH flares. We summarize our conclusions in Section \ref{sec:conclusion}. The details of the Maxwell-Bloch equations (MBEs) are given in \ref{app:mbe}, while \ref{app:diag} describes the coherence diagnostics used in Section \ref{sec:results}, and \ref{app:parameters} provides additional fitting parameters and diagnostic plots for the modelling results.

\section{Model}
\label{sec:model}

\subsection{Maxwell--Bloch framework}
We describe each flaring velocity channel as an ensemble of two-level molecules interacting with the radiation field and follow the coupled evolutions of the population inversion density, the macroscopic polarization, and the radiation field with the one-dimensional MBEs (see \ref{app:mbe}). The MBEs cover a continuum of responses from the quasi-steady maser to fast transient superradiance regimes \citep{Rajabi2020, Rashidi2026b}. Where a given solution lies on this continuum is determined by comparing its level of coherence to that expected from steady-state maser, which we quantify at the end of this section.

The medium associated with a velocity channel is characterized by a reference population inversion density $n_0$, a sample length $L$, and the timescales $T_1$ and $T_2$ for non-coherent relaxation of the inversion and dephasing of the polarization, respectively. The transition is identified by its wavelength $\lambda$ and spontaneous-emission lifetime $\tau_\mathrm{sp}$, which combined with the inverted column density $n_0L$ yields the characteristic superradiance timescale

\begin{equation} 
T_{R,0} = \frac{8\pi \tau_\mathrm{sp}}{3\lambda^{2} \left(n_0 L\right)}. \label{eq:TR} 
\end{equation} 
For a medium with a net population inversion resulting from a constant pump, $T_{R,0} < T_1, T_2$ is the condition under which superradiance can develop. With a time-dependent pump, however, $T_{R,0}$ as defined in Eq.~(\ref{eq:TR}) no longer carries the same meaning, since the inverted column density at the onset of a burst is set by the pump history rather than by $n_0 L$. We thus use $T_{R,0}$ only to compare channels or transitions. 

For the 6.7~GHz methanol transition, $\lambda = 4.50\times10^{-2}$~m and $\tau_\mathrm{sp} = 6.28\times10^{8}$~s \citep{Muller2005}, while for the 6.035~GHz OH line, $\lambda = 4.97\times10^{-2}$~m and $\tau_\mathrm{sp} = 6.32 \times 10^8$~s \citep{Destombes1977}. The left- and right-circularly polarized (LCP and RCP, respectively) components of the OH line are modelled as independent samples of the same transition. The channels are distinguished by their values of the inverted column 
density $n_0L$, which the fits constrain as a product rather than $n_0$ and $L$ separately \citep{Rajabi2019}.

\subsection{Pump model and fitting}

The population inversion is maintained by a constant pump $\Lambda_0 = n_0/T_1$ \footnote{More precisely, $\Lambda_0 = n_0 \cos\theta_0/T_1$, where $\theta_0 = 2/\sqrt{N}$ is the initial Bloch angle and $N$ is the total number of molecules initially participating. Because $N \gg 1$, $\cos\theta_0 \simeq 1$.}, and is also driven by a time-dependent phenomenological pump
\begin{equation}
\Lambda_n(\tau) = \Lambda_\mathrm{slow}(\tau) + \Lambda_\mathrm{periodic}(\tau),
\label{eq:pump}
\end{equation}
written as the sum of slow and periodic families. The slow family produces the drifting quiescent level with an isolated pulse,
\begin{equation}
\Lambda_\mathrm{slow}(\tau) = \Lambda_s\, \mathrm{sech}^{2}\!\left(\frac{\tau - \tau_s}{T_s}\right),
\label{eq:slow}
\end{equation}
whose widths satisfy $T_s \gg T_1, T_2$. The periodic family drives the flares,
\begin{equation}
\Lambda_\mathrm{periodic}(\tau) = \sum_{m} \Lambda_{1,m}\, \mathrm{sech}^{2}\!\left(\frac{\tau - \tau_0 - mP}{T_p}\right),
\label{eq:periodic}
\end{equation}
with recurrence period $P$ and width $T_p \lesssim T_1, T_2$ common to all cycles, while the amplitudes $\Lambda_{1,m}$ differ between cycles, and the offset $\tau_0$ aligns the solution with the data. Because both families act on the same inversion, the response to a periodic pulse depends on the state in which the slow pump has left the medium, and the baseline is therefore fitted together with the flares, rather than removed beforehand, for a more comprehensive analysis.

The period of each channel is set to the value between 92.0~d and 92.9~d, adopted from \citet{Macleod2021}, while $T_1 = 36.1$~d, $T_2 = 3.35$~d, $T_p = 1$~d, and $L = 5.62\times10^{12}$~m are held fixed and shared by all channels of both transitions. The MBEs are integrated along the sample with a fourth-order Runge--Kutta scheme (see \ref{app:mbe}), with the periodic pump switched on only after the transient associated with the initial state has decayed and the system settled \citep{Rajabi2023}. The emergent intensity at $z = L$ is scaled to the observed flux density by a single factor per channel, which absorbs beaming, distance, and the number of unresolved samples contributing to the channel. The remaining parameters, including $n_0$, the broad-pump parameters,
and the cycle-dependent amplitudes $\Lambda_{1,m}$, were adjusted
manually, guided by the unweighted sum of squared residuals over the
selected modelling interval. The resulting solutions are representative
rather than unique, with $\tau_0$ adjusted separately to align the model
with the observations in time. 
\subsection{Coherence diagnostics}
We locate each solution along the maser--superradiance continuum using the two coherence diagnostics developed by \citet{Rashidi2026b} and defined in~\ref{app:diag}. The first, $\varepsilon_P$ (see equation \ref{eq:epsP}), measures how far the polarization departs from that of the steady-state maser response, namely, the value it would take if it adjusted instantaneously to the radiation field and inversion, and is close to zero when the medium tracks the pump. The second, $\Omega T_2$ (see equation \ref{eq:OmegaT2}), compares the Rabi frequency of the emergent radiation field with the dephasing rate. When $\Omega T_2\ll1$, the dephasing process inhibits coherence buildup in the system. Both are evaluated within each modelled flare and reported as the median and range across the flares of a solution, with the same floor, weighting, and window conventions as \citet{Rashidi2026b}, so that the values can be compared directly with the 6.7~GHz sample analyzed there.

\section{Data}
\label{sec:data}

The maser light curves analyzed in this work were obtained with the 26-m radio telescope of the HartRAO\footnote{See \url{http://www.hartrao.ac.za/spectra/} for more information.}. The 6.7~GHz methanol data were obtained between Modified Julian Days (MJD) 57812 and 61176 (February 2017 -- May 2026). The 6.035~GHz OH data were obtained from MJD 58187 to 60212 (March 2018 -- September 2023). The methanol and OH lines have a velocity resolution of 0.044~\kms and 0.049~\kms as well as the average root-mean-square $1\sigma$ noise level of 1.2~Jy and 0.3~Jy, respectively. Although the spectral coverage of both transitions spans more than 20~\kms, periodic flaring is detected only between $-71$ and $-66$~\kms; the analysis therefore focuses on this velocity range.

The selected velocity samples are separated by 0.5~\kms, which combines multiple components to reduce noise but captures general features of flaring. The periodicity used to model each sample is correspondingly adopted from Table 2 in \citet{Macleod2021} wherein they determined the periods from the Lomb-Scargle periodogram and the time difference between consecutive peaks of flaring features.

\section{Results and Discussion}
\label{sec:results}

\begin{figure}[t]
    \centering
    \includegraphics[width=\linewidth]{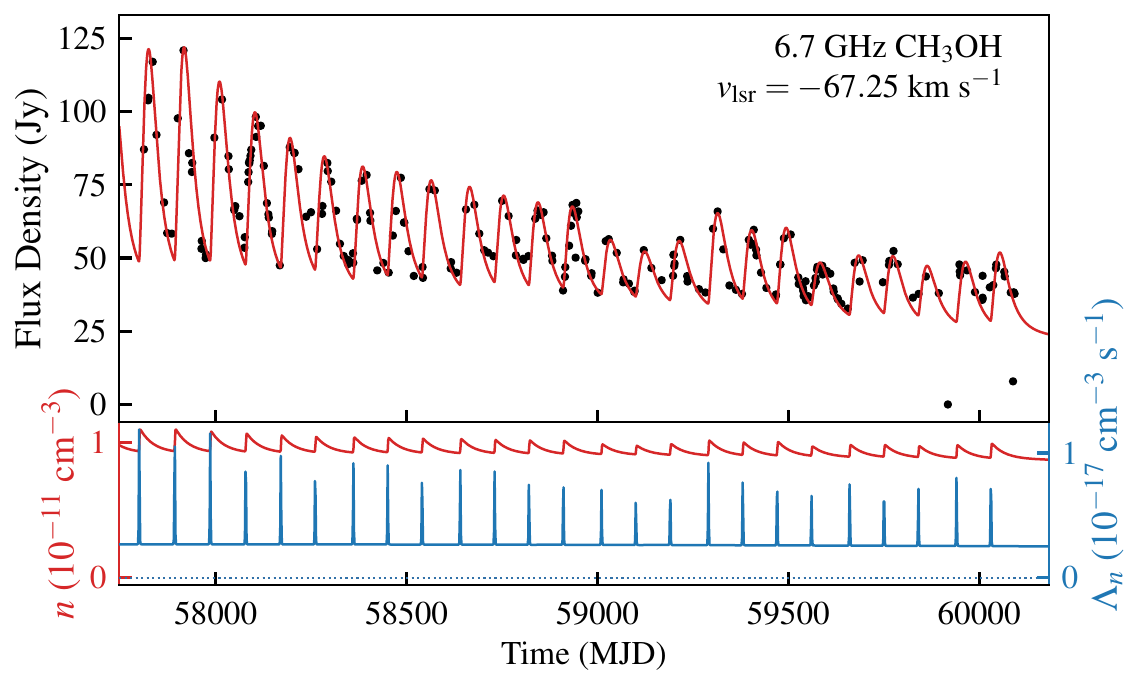}
    \caption{Top: periodic flares of the 6.7~GHz methanol transition line in G323 at $v_\text{lsr}=-67.25$~\kms (black dots) and the scaled flux density from the MBEs fit (red curve). Bottom: pump signal (blue) and the population inversion response to it (red).}
    \label{fig:CH3OH_-67.25}
\end{figure}

\begin{figure}[tp!]
    \centering
    \includegraphics[width=\linewidth]{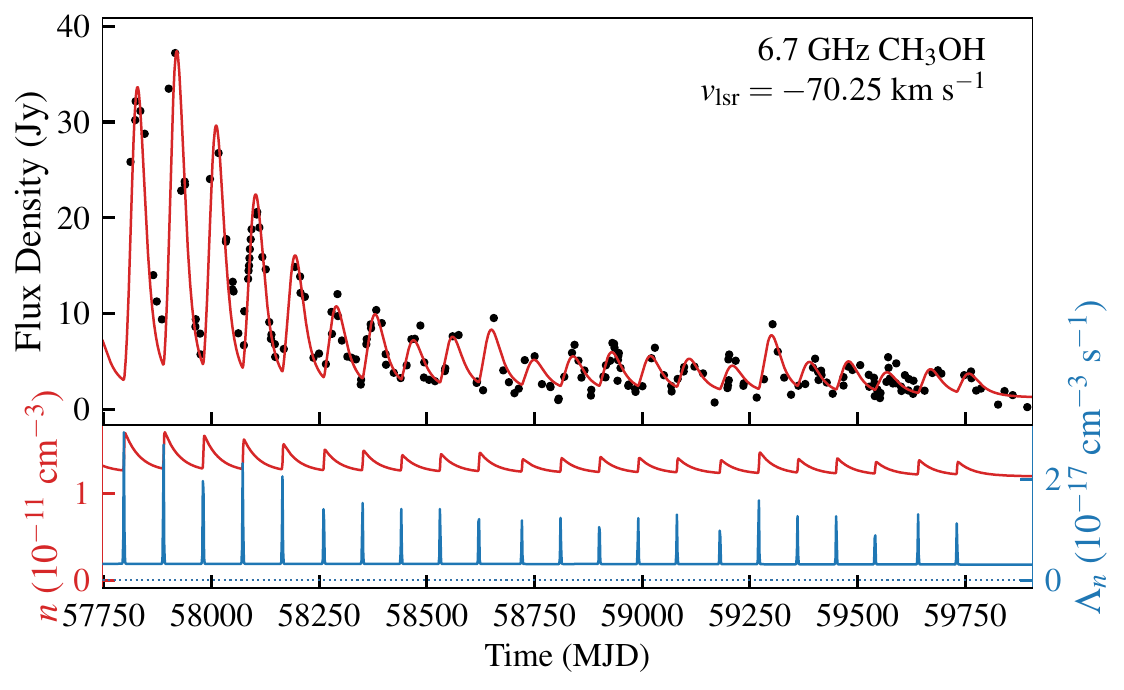}
    \caption{Same as Fig.~\ref{fig:CH3OH_-67.25} but for $v_{\text{lsr}}=-70.25$~\kms.} 
    \label{fig:CH3OH_-70.25}
\end{figure}

\begin{figure}[t]
    \centering
    \includegraphics[width=\linewidth]{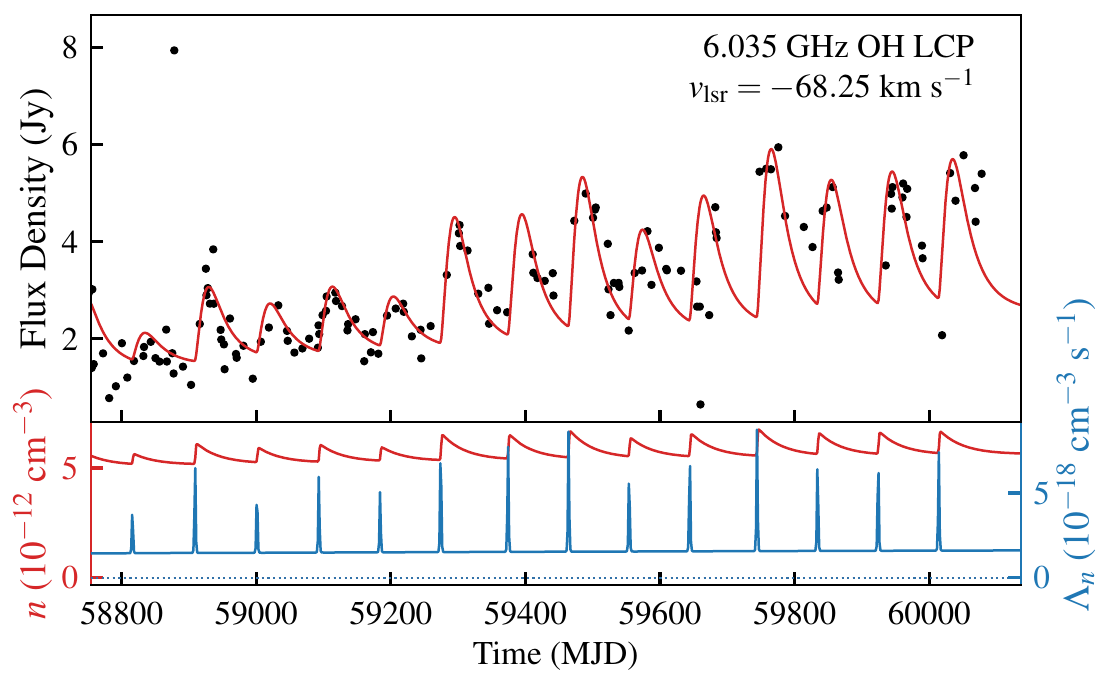}
    \caption{Top: periodic flares of the 6.035~GHz OH LCP transition line in G323 at $v_\text{lsr}=-68.25$~\kms (black dots) and the scaled flux density from the MBEs fit (red curve). Bottom: pump signal (blue) and the population inversion response to it (red).}
    \label{fig:OH_LCP_-68.25}
\end{figure}

\begin{figure}[tp!]
    \centering
    \includegraphics[width=\linewidth]{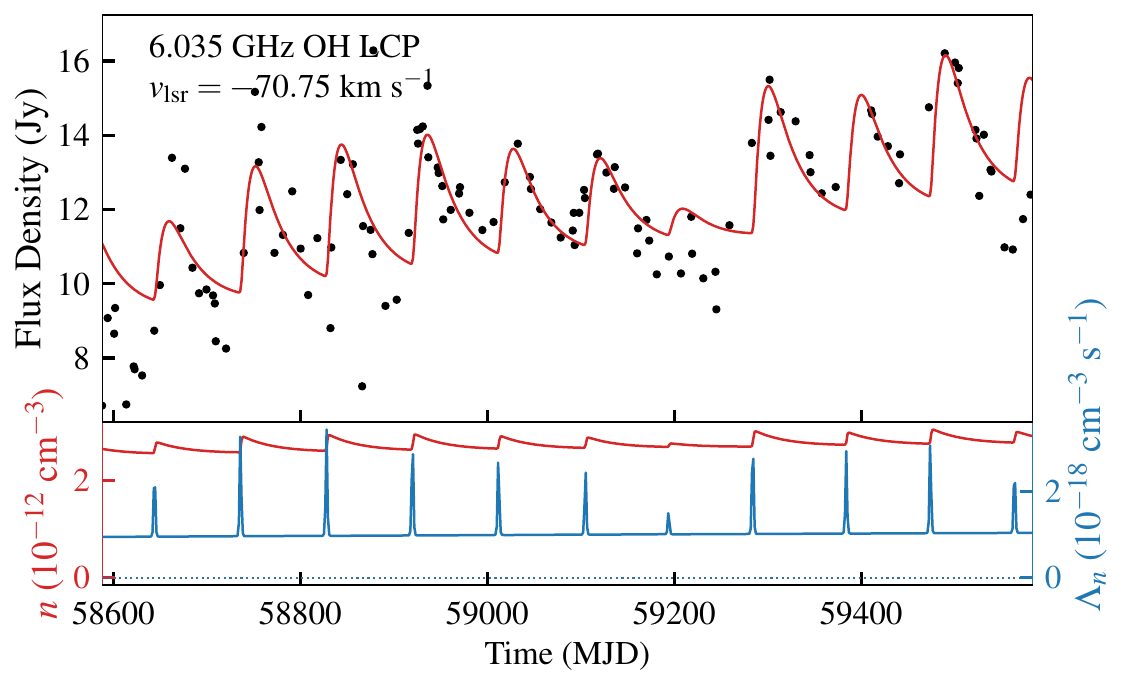}
    \caption{Same as Fig.~\ref{fig:OH_LCP_-68.25} but for $v_{\text{lsr}}=-70.75$~\kms.} 
    \label{fig:OH_LCP_-70.75}
\end{figure}

We model the flare profiles in selected velocity channels of the 6.7~GHz methanol transition and the left- and right-circularly polarized components of the 6.035~GHz OH transition in G323, using the parameters described in Sec.~\ref{sec:model}. Additional fitting parameters are provided in~\ref{app:parameters}. Velocities are quoted with respect to the local standard of rest, $v_\mathrm{lsr}$. For each velocity channel, the analysis is restricted to the interval over which recurrent periodic flaring is clearly identifiable. The same channel-dependent intervals are used for the model fits, coherence diagnostics, and figures.

Figs. \ref{fig:CH3OH_-67.25} and \ref{fig:CH3OH_-70.25} show the 6.7~GHz methanol flares at $v_{\text{lsr}}=-67.25$~\kms and $-70.25$~\kms. The top panel shows the HartRAO data (black dots) and MBE fits (red curve), while the bottom panel shows the evolution of the inverted population density (red curve) and excitation pump (blue curve). The two velocity channels exhibit periodic flares with periods of 92.9~d and 92.0~d, 
respectively, superposed on baselines that gradually decline with time. The $v_{\text{lsr}}=-67.25$~\kms component (Fig.~\ref{fig:CH3OH_-67.25}) contains the brightest flare among the modelled channels and transitions, reaching a peak flux density of approximately 120~Jy.

\begin{figure}[th!]
    \centering
    \includegraphics[width=\linewidth]{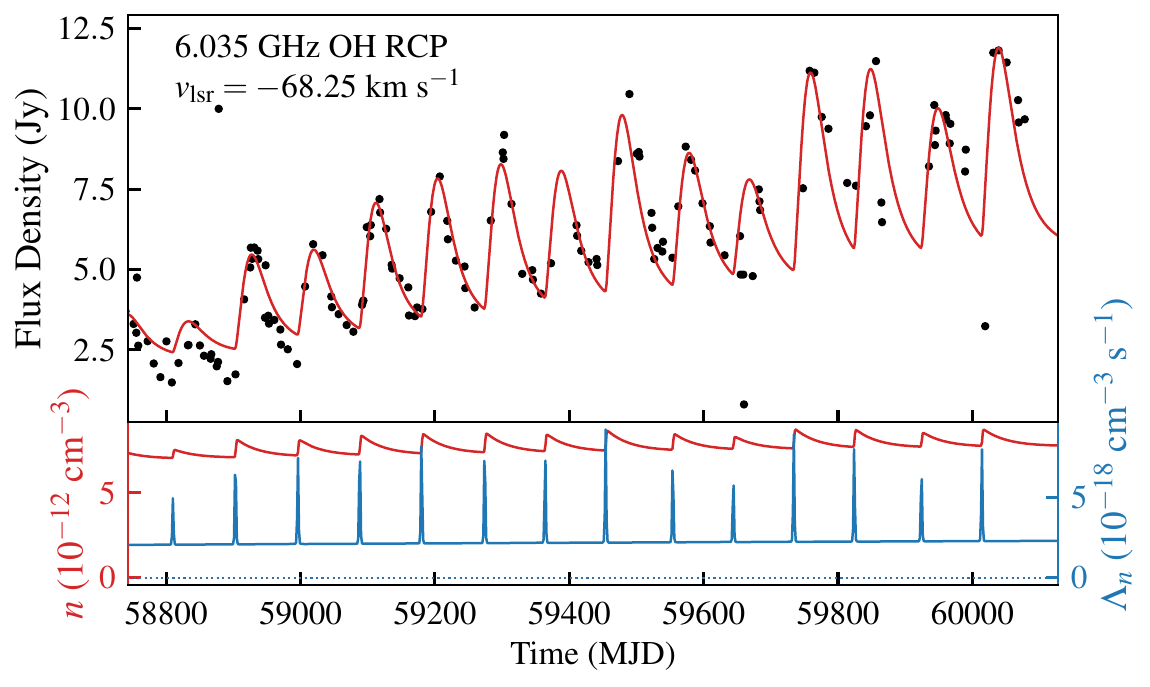}
    \caption{Top: periodic flares of the 6.035~GHz OH RCP transition line in G323 at $v_\text{lsr}=-68.25$~\kms (black dots) and the scaled flux density from the MBEs fit (red curve). Bottom: pump signal (blue) and the population inversion response to it (red).} 
    \label{fig:OH_RCP_-68.25}
\end{figure}

\begin{figure}[th!]
    \centering
    \includegraphics[width=\linewidth]{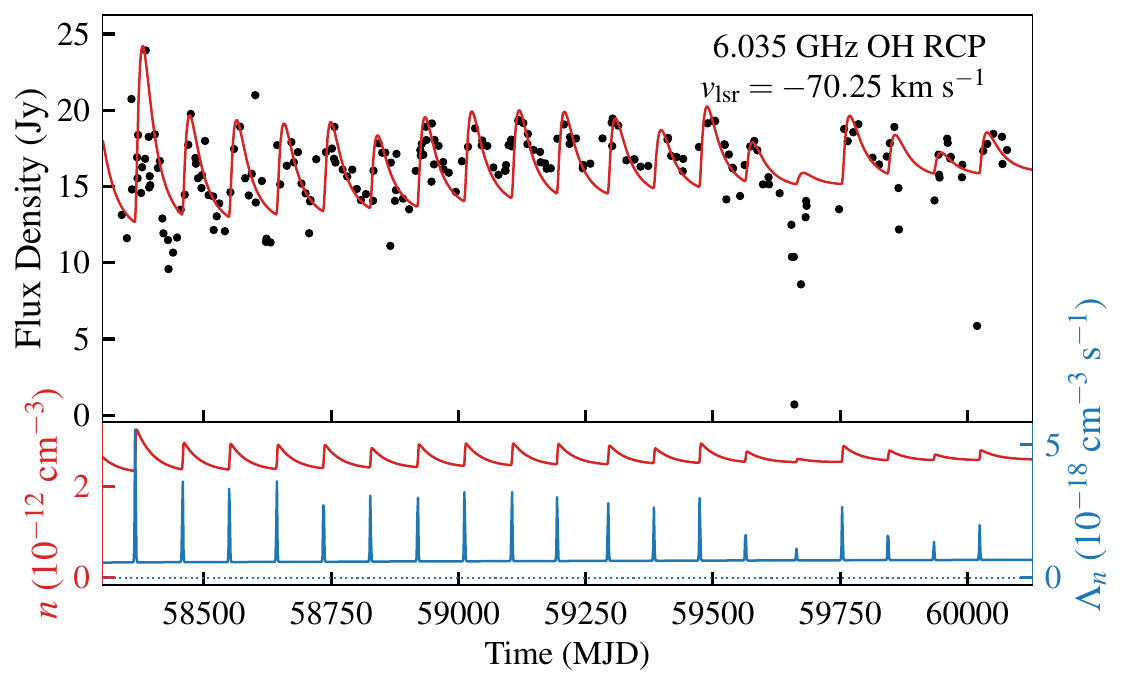}
    \caption{Same as Fig.~\ref{fig:OH_RCP_-68.25} but with $v_{\text{lsr}}=-70.25$~\kms.} 
    \label{fig:OH_RCP_-70.25}
\end{figure}

The LCP components of 6.035~GHz OH transition at $v_\text{lsr}=-68.25$~\kms and $-70.75$~\kms are shown in Figs.~\ref{fig:OH_LCP_-68.25} and \ref{fig:OH_LCP_-70.75}, respectively. The corresponding RCP components at $v_\text{lsr}=-68.25$~\kms and $-70.25$~\kms are shown in Figs.~\ref{fig:OH_RCP_-68.25} and \ref{fig:OH_RCP_-70.25}, respectively. These OH flares are synchronized with the methanol flares shown in
Figs.~\ref{fig:CH3OH_-67.25} and \ref{fig:CH3OH_-70.25} and have similar periods, ranging from 92.1 to 92.5~d. The OH monitoring began at MJD~58187, later than the methanol monitoring; because no earlier OH observations are available, we cannot determine whether the OH flares were already periodic before this date. In contrast to the declining methanol emission, both the LCP and RCP OH components exhibit slowly increasing baselines. According to \citet{Macleod2021}, the LCP and RCP emission peaks at different velocities, with the stronger RCP peak occurring near $v_\text{lsr}=-70.3$~\kms and the weaker LCP peak near
$v_\text{lsr}=-70.6$~\kms. The similar periods and contemporaneous variability observed across the different transitions and species are consistent with a common periodic excitation driver.

\begin{figure}[t!]
    \centering
    \includegraphics[width=0.95\linewidth]{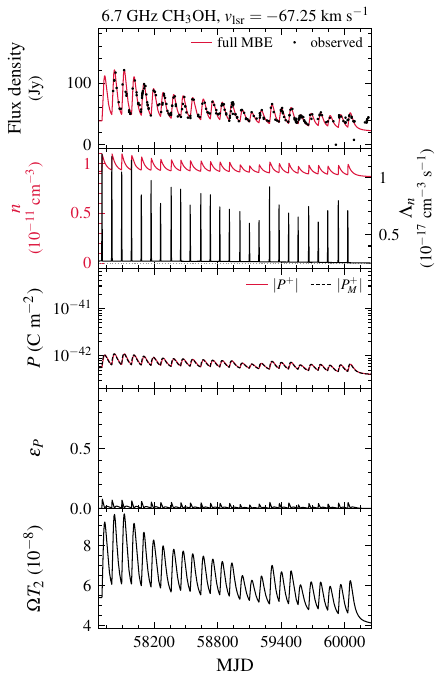}
    \caption{Coherence diagnostics for the 6.7~GHz methanol flare at $v_\text{lsr}=-67.25$~\kms of Fig.~\ref{fig:CH3OH_-67.25}. The first two panels are identical to those in Fig.~\ref{fig:CH3OH_-67.25}. From middle to bottom, the panels show the magnitudes of the full polarization $|P^+|$ (solid red) and instantaneous maser-limit polarization $|P_M^+|$ (dashed black); the column-integrated departure $\varepsilon_P$; and $\Omega T_2$, which compares the emitted field with the dephasing rate. The polarization amplitudes and $\Omega T_2$ are evaluated at the sample output, whereas $\varepsilon_P$ is integrated along the sample. The diagnostics place the fitted solution close to the maser limit.}
    \label{fig:diagnostic_methanol_-67.25}
\end{figure}

As discussed below, the coherence diagnostics place the G323 solutions close to the maser limit. As pointed out by 
\citet{Rashidi2026}, when the pump recurrence period is comparable to or shorter than the time required for the system to return to its pre-pulse quiescent state, each subsequent pulse arrives before full relaxation has occurred. The resulting flare therefore begins from an elevated population inversion, which can produce a more nearly symmetric profile within each cycle than in cases where the system returns to quiescence between successive pulses \citep{Rajabi2023,Rashidi2025}. The recurrence period in G323 is therefore likely too short for the system to relax fully between flares.

The coherence diagnostics for the 6.7~GHz methanol solution at $v_\text{lsr}=-67.25$~\kms are shown in Fig.~\ref{fig:diagnostic_methanol_-67.25} as a representative example. The magnitude of the full polarization, $|P^+|$, closely follows that of the instantaneous maser-limit polarization, $|P_M^+|$, while the column-integrated departure $\varepsilon_P$ remains small. These results place the solution close to the maser limit. This classification is further supported by $\Omega T_2\sim10^{-8}\ll1$, indicating that dephasing strongly inhibits the buildup of coherence. The corresponding diagnostics for the other modelled methanol and OH velocity channels are presented in~\ref{app:parameters} and yield the same 
classification.

The long-term evolution of the 6.7~GHz methanol emission in G323 was initially interpreted as evidence of an accretion burst similar to those observed in S255IR-NIRS3, NGC~6334I, and G358.93$-$0.03. \citet{Wolf2024} subsequently confirmed the accretion burst using archival infrared observations and SOFIA/HAWC+ measurements. Their reconstructed $K_{\rm s}$-band light curve rose rapidly, reached a maximum near MJD~56535, and then declined approximately exponentially. The long-term variation of the integrated 6.7~GHz methanol flux closely follows this infrared evolution. Because Class~II methanol masers are radiatively pumped by mid-infrared emission from warm dust \citep{Cragg2005,Sobolev1997}, the declining methanol baseline is consistent with the fading infrared emission following the accretion burst.

In contrast, models indicate that the 6.035~GHz OH maser is favoured in relatively cool, dense gas with a sufficiently high OH column density \citep{Cragg2002}. Because the methanol and OH maser sites in G323 may be separated by up to $\sim3800$~au, they may sample different local excitation conditions \citep{Macleod2021}. The increasing OH baseline may therefore reflect an evolution of the physical conditions in the OH-emitting region, although the specific cause remains uncertain.

\section{Conclusion}
\label{sec:conclusion}

We have modelled the synchronized periodic flaring of the 6.7~GHz methanol and 6.035~GHz OH transitions in G323 using the one-dimensional Maxwell--Bloch framework. Periodic excitation pulses superposed on slowly varying pump components reproduce the principal flare profiles 
and evolving baselines across the selected velocity channels. The declining methanol baseline is consistent with the fading infrared emission following the reported accretion burst, whereas the origin of the increasing OH baseline remains uncertain. The similar periods observed across different velocity channels and transitions are consistent with a common periodic pump. Coherence diagnostics place all fitted methanol and OH solutions close to the maser limit.

\section*{Acknowledgments}

M.H.'s research is funded through the Natural Sciences and Engineering Research Council of Canada (NSERC) Discovery Grant RGPIN-2024-05242. F.R.'s research is supported by the NSERC Discovery Grant RGPIN-2024-06346.

\section*{Declaration of generative AI and AI-assisted technologies in the manuscript preparation process}

During the preparation of this work, the authors used ChatGPT to improve readability through grammar and language refinement. The authors reviewed and edited the output as needed and take full responsibility for the content of the publication.

\section*{Data availability}

The observational data used in this study are available through the HartRAO spectral monitoring archive. The model parameters reported in the article and additional numerical
outputs available from the corresponding author support reproduction of the fitted solutions.

\section*{Declaration of competing interest}

The authors declare that they have no known competing financial
interests or personal relationships that could have appeared to
influence the work reported in this paper.

\appendix

\section{Maxwell--Bloch Equations}
\label{app:mbe}

The one-dimensional Maxwell--Bloch formulation adopted in this work
follows the standard treatment under the rotating-wave and slowly
varying envelope approximations
\citep{Gross1982,Benedict1996}, as used in previous astronomical
applications \citep{Rajabi2019,Rajabi2023}. Each modelled velocity
channel is represented by an effective cylindrical sample of length
$L$ and cross-sectional area $A$, with radiation propagating along
the cylinder axis, taken to be the $z$-direction. We impose a unit
Fresnel number,
\begin{equation}
F=\frac{A}{\lambda L}=1,
\label{eq:fresnel_appendix}
\end{equation}
where $\lambda$ is the wavelength of the modelled transition. This
condition gives $A=\lambda L$.

Using the retarded time $\tau=t-z/c$ the Maxwell--Bloch equations used in the calculations are

\begin{align}
\frac{\partial n}{\partial \tau}
&=
\frac{2i}{\hbar}
\left(
P^{+}E^{+}-P^{-}E^{-}
\right)
-\frac{n}{T_1}
+\Lambda_0
+\Lambda_n(\tau),
\label{eq:mbe_n}
\\
\frac{\partial P^{+}}{\partial \tau}
&=
\frac{id^{2}}{\hbar}E^{-}n
-\frac{P^{+}-P_0^{+}}{T_2},
\label{eq:mbe_P}
\\
\frac{\partial E^{+}}{\partial z}
&=
\frac{i\omega_0}{2\epsilon_0c}P^{-}.
\label{eq:mbe_E}
\end{align}

Here, $n$ is the population-inversion density, $P^{+}$ is the
positive-frequency envelope of the macroscopic polarization, and
$E^{+}$ is the positive-frequency envelope of the electric field.
The quantity $d$ is the magnitude of the transition dipole moment,
$\omega_0$ is the angular transition frequency, $\epsilon_0$ is the
vacuum permittivity, and $c$ is the speed of light. The
negative-frequency components satisfy
\begin{equation}
P^{-}=(P^{+})^{*},
\qquad
E^{-}=(E^{+})^{*}.
\label{eq:negative_components}
\end{equation}
The terms $-n/T_1$ and $-P^{+}/T_2$ describe
non-coherent relaxation of the population inversion and dephasing of
the polarization, respectively. The quantity $P_0^{+}$, defined below, is a small
reference polarization that seeds the evolution of the system.

The constant pump is more precisely
\begin{equation}
\Lambda_0=\frac{n_0\cos\theta_0}{T_1},
\qquad
\theta_0=\frac{2}{\sqrt{N}},
\label{eq:constant_pump_appendix}
\end{equation}
where $\theta_0$ is the initial Bloch angle and $N$ is the number of
molecules participating in the effective sample. Because $N\gg1$,
$\theta_0\ll1$ and $\cos\theta_0\simeq1$, so that
\begin{equation}
\Lambda_0\simeq\frac{n_0}{T_1}.
\end{equation}
The reference polarization is set by the same angle,
\begin{equation}
    P_0^{+}=\frac{n_0d}{2}\sin\theta_0\simeq\frac{n_0d}{\sqrt{N}}.
\label{eq:P0}
\end{equation}
The time-dependent contribution $\Lambda_n(\tau)$ is the sum of the
slowly varying and periodic pump components defined in
Eqs.~(\ref{eq:slow}) and (\ref{eq:periodic}), respectively. Thus,
$\Lambda_0+\Lambda_n(\tau)$ is the total inversion-pump rate appearing
in Eq.~(\ref{eq:mbe_n}). 

The polarization is proportional to the coherence developed among the molecules,
\begin{equation}
    P^{+} = \frac{n_0 d}{2}\,R^{+}, \qquad
    P^{+}_{0} = \frac{n_0 d}{2}\,R^{+}_{0}, \qquad
    R^{+}_{0} = \sin\theta_0,
    \label{eq:coherence}
\end{equation}
where $R^{+}$ is the dimensionless coherence, with $|R^{+}| \le 1$. It arises from the off-diagonal elements of the two-level density matrix, which describe the phase correlation between the upper and lower states \citep{Benedict1996}. 

\section{Response diagnostics}
\label{app:diag}

We use the coherence diagnostics introduced by \citet{Rashidi2026b}. The instantaneous maser-limit polarization is obtained by setting $\partial P^{+}/\partial\tau = 0$ in Eq.~(\ref{eq:mbe_P}), which gives
\begin{equation}
    P^{+}_{\rm M} = P^{+}_{0} + \frac{i d^{2} T_2}{\hbar}\,E^{-} n .
    \label{eq:P_M}
\end{equation}
With $\zeta = z/L$, we quantify the column-integrated departure of the full polarization from its instantaneous maser-limit value as
\begin{equation}
    \varepsilon_P(\tau) =
    \frac{\displaystyle\int_0^1 \left|P^{+} - P^{+}_{\rm M}\right| d\zeta}
         {\displaystyle\int_0^1 \left(|P^{+}| + |P^{+}_{\rm M}|\right) d\zeta + P_{\rm floor}} .
    \label{eq:epsP}
\end{equation}
This quantity lies between zero and unity and approaches zero when the full polarization closely follows its instantaneous maser-limit value.

The polarization floor is defined as
\begin{equation}
P_{\mathrm{floor}}
=
\max
\left(
\eta P_{\mathrm{ref}},
\kappa P_{\mathrm{num}}
\right),
\label{eq:coherence_floor}
\end{equation}
where
\begin{equation}
P_{\mathrm{ref}}
=
\max_{\zeta,\tau}
\left(
|P^{+}|+|P_{\mathrm{M}}^{+}|
\right).
\end{equation}
Here, $P_{\mathrm{num}}$ is the median magnitude of the difference in
$P^{+}$ between the adopted numerical grid and a grid refined by a
factor of two in both $\tau$ and $\zeta$, evaluated over quiescent
intervals. We adopt $\eta=10^{-6}$ and $\kappa=5$, following
\citet{Rashidi2026b}.

For each modelled flare, we summarize $\varepsilon_P(\tau)$ over the
flare interval $[\tau_a,\tau_b]$, defined as the FWHM of the modelled flare, using the polarization-weighted mean
\begin{equation}
\left\langle\varepsilon_P\right\rangle_{\mathrm{flare}}
=
\frac{
\displaystyle
\int_{\tau_a}^{\tau_b}
W_P(\tau)\,
\varepsilon_P(\tau)\,
d\tau
}{
\displaystyle
\int_{\tau_a}^{\tau_b}
W_P(\tau)\,
d\tau
},
\label{eq:eps_flare}
\end{equation}
where
\begin{equation}
W_P(\tau)
=
\int_0^1
\left(
|P^{+}|+|P_{\mathrm{M}}^{+}|
\right)
\,d\zeta.
\label{eq:coherence_weight}
\end{equation}
This weighting suppresses contributions from intervals in which both
the full and maser-limit polarizations are negligible.

As a complementary diagnostic, we use the Rabi frequency of the
output field,
\begin{equation}
\Omega(\tau)
=
\frac{2d}{\hbar}
\left|E^{+}(L,\tau)\right|,
\label{eq:rabi_frequency}
\end{equation}
and evaluate
\begin{equation}
\left(\Omega T_2\right)_{\mathrm{max}}
=
\max_{\tau_a\leq\tau\leq\tau_b}
\left[
\Omega(\tau)T_2
\right].
\label{eq:OmegaT2}
\end{equation}
When $\Omega T_2\ll1$, dephasing acts faster than the output field can
drive the coherence, and the solution remains close to the maser
limit. Larger values indicate that the field acts on a timescale
comparable to or shorter than $T_2$.

Both diagnostics are evaluated separately for every modelled flare. For each solution, we report their median and range across the
modelled flares in Table~\ref{tab:diag}.
\section{Fitting Parameters and Coherence Diagnostics}
\label{app:parameters}

\setcounter{figure}{0}

This appendix presents the coherence diagnostics for the remaining 
modelled methanol and OH velocity channels and summarizes the principal 
parameters of the Maxwell--Bloch fits.
\begin{figure}[H]
    \centering
    \includegraphics[width=1\linewidth]{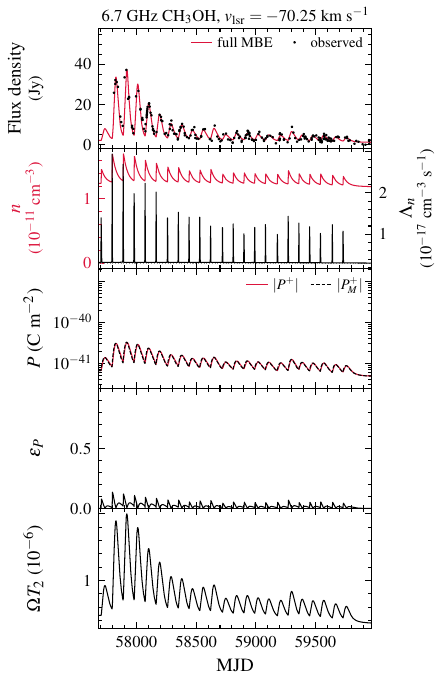}
    \caption{Coherence diagnostics for the 6.7~GHz methanol transition at $v_\text{lsr}=-70.25$~\kms. The first two panels are identical to those of Fig.~\ref{fig:CH3OH_-70.25}. From middle to bottom, the panels show the magnitudes of the full polarization $|P^+|$ (solid red) and instantaneous maser-limit polarization $|P_M^+|$ (dashed black); the column-integrated departure $\varepsilon_P$; and $\Omega T_2$, which compares the emitted field with the dephasing rate. The polarization amplitudes and $\Omega T_2$ are evaluated at the
sample output, whereas $\varepsilon_P$ is integrated along the sample. The diagnostics place the fitted solution close to the maser limit.}
    \label{fig:diagnostics_methanol_-70.25}
\end{figure}

\begin{figure}[H]
    \centering
    \includegraphics[width=1\linewidth]{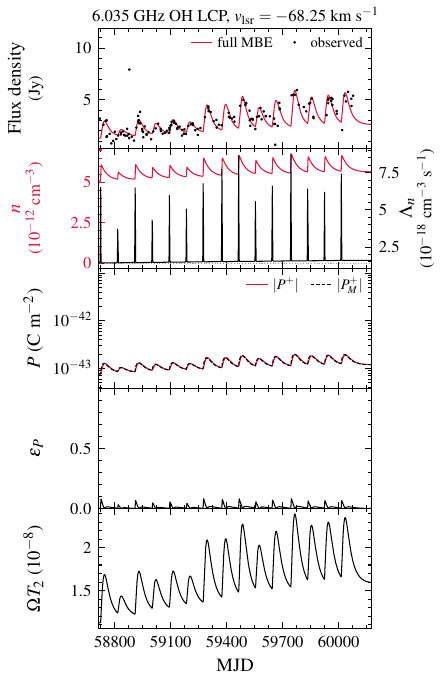}
    \caption{Same as Fig.~\ref{fig:diagnostics_methanol_-70.25} but for the 6.035~GHz OH LCP transition at $v_\text{lsr}=-68.25$~\kms (Fig.~\ref{fig:OH_LCP_-68.25}). The diagnostics place the fitted solution close to the maser limit.}
    \label{fig:diagnostics_OH_LCP_-68.25}
\end{figure}

\begin{figure}[H]
    \centering
    \includegraphics[width=1\linewidth]{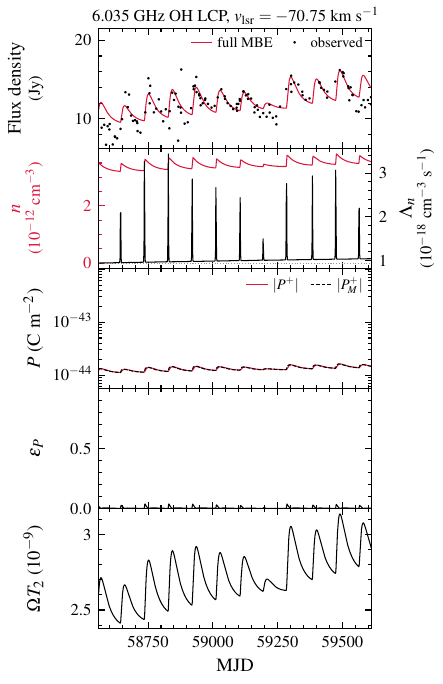}
    \caption{Same as Fig.~\ref{fig:diagnostics_methanol_-70.25} but for the 6.035~GHz OH LCP transition at $v_\text{lsr}=-70.75$~\kms (Fig.~\ref{fig:OH_LCP_-70.75}). The diagnostics place the fitted solution close to the maser limit.}
    \label{fig:diagnostics_OH_LCP_-70.75}
\end{figure}

\begin{figure}[H]
    \centering
    \includegraphics[width=1\linewidth]{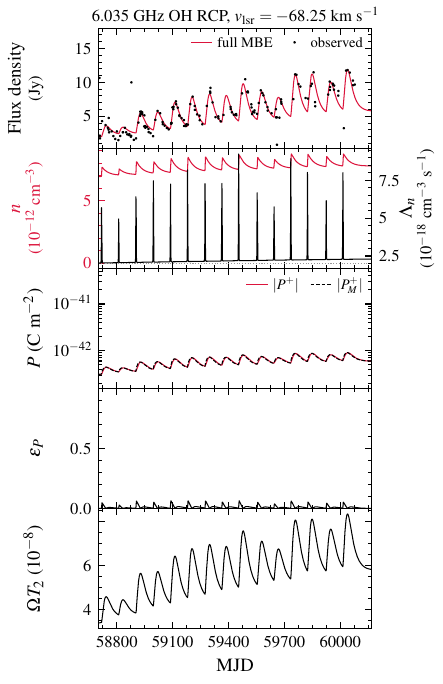}
    \caption{Same as Fig.~\ref{fig:diagnostics_methanol_-70.25} but for the 6.035~GHz OH RCP transition at $v_\text{lsr}=-68.25$~\kms (Fig.~\ref{fig:OH_RCP_-68.25}). The diagnostics place the fitted solution close to the maser limit.}
    \label{fig:diagnostics_OH_RCP_-68.25}
\end{figure}

\begin{figure}[H]
    \centering
    \includegraphics[width=1\linewidth]{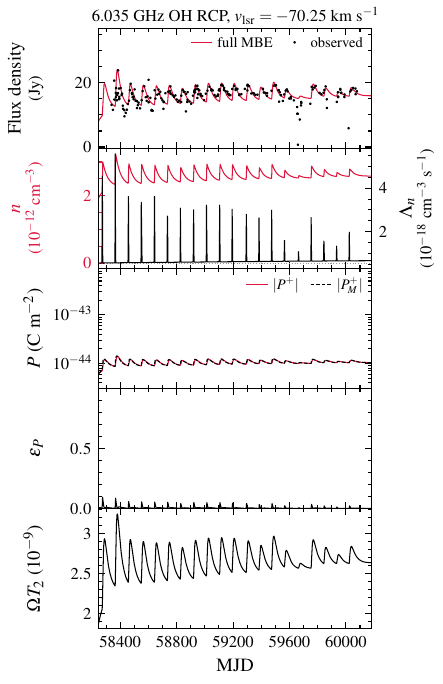}
    \caption{Same as Fig.~\ref{fig:diagnostics_methanol_-70.25}, but for the 6.035~GHz OH RCP solution at $v_\text{lsr}=-70.25$~\kms, corresponding to Fig.~\ref{fig:OH_RCP_-70.25}. The diagnostics place this solution close to the maser limit.}
    \label{fig:diagnostics_OH_RCP_-70.25}
\end{figure}

\begin{table*}[ht]
\caption{Principal parameters of the Maxwell--Bloch fits. As previously mentioned, $T_1 = 36.1$~d, $T_2 = 3.35$~d, $L = 5.62\times10^{12}$~m and the pulse FWHM $\Delta t_{p,1/2} = 1.76$~d ($T_p = 1$~d) are common to all channels. The constant pump rate $\Lambda_0\simeq n_0/T_1$; pulse amplitudes are in units of $\Lambda_0$. The timescale $T_{R,0}$ is defined as in equation (\ref{eq:TR}) and represents the characteristic timescale with only $\Lambda_0$ present, prior to the arrival of the pump $\Lambda_n$. The slow pulse is centred at MJD 57641 with FWHM $1.76\times10^{4}$~d for CH$_3$OH, and at MJD 61884 with FWHM $1.32\times10^{4}$~d for OH.}
\label{tab:params}
\centering
\footnotesize
\setlength{\tabcolsep}{8pt}
\begin{tabular}{llccccccc}
\hline
Transition & $v_\mathrm{lsr}$ & Interval & $P$ & $\Lambda_0$ & $\Lambda_{1,m}/\Lambda_0$ & $\Lambda_s/\Lambda_0$ & $n_0L$ & $T_{R,0}$ \\
 & (km\,s$^{-1}$) & (MJD) & (d) & ($10^{-19}$ cm$^{-3}$ s$^{-1}$) & & & ($10^{2}$ cm$^{-2}$) & (d) \\
\hline
CH$_3$OH 6.7 GHz & $-67.25$ & 57747--60183 & 92.9 & 2.85 & 14--36  & 9.4 & 4.99 & 6.03 \\
                 & $-70.25$ & 57747--59906 & 92.0 & 7.28 & 11--36  & 4.5 & 12.8 & 2.36  \\
\hline
OH 6.035 GHz LCP & $-68.25$ & 58754--60136 & 92.3 & 2.01 & 14--36  & 8.5 & 3.52 & 7.06 \\
                 & $-70.75$ & 58588--59583 & 92.1 & 0.70 & 8.3--36 & 16  & 1.22 & 20.4 \\
\hline
OH 6.035 GHz RCP & $-68.25$ & 58744--60128 & 92.5 & 1.96 & 15--36  & 12  & 3.44 & 7.22 \\
                 & $-70.25$ & 58301--60128 & 92.4 & 1.58 & 2.8--36 & 4.5 & 2.77 & 8.98 \\
\hline
\end{tabular}
\end{table*}

\begin{table*}[t]
\caption{Coherence diagnostics for the Maxwell--Bloch solutions. Each flare within a fitted interval is analyzed separately, and the tabulated values are the median over the $N_{f}$ modelled flares, with the range given in parentheses.}
\label{tab:diag}
\centering
\footnotesize
\setlength{\tabcolsep}{10pt}
\begin{tabular}{llcccll}
\hline
Transition & $v_\mathrm{lsr}$~(\kms) & MJD interval & $N_{f}$ & $\langle \varepsilon_P\rangle_\mathrm{flare}$ & $(\Omega T_2)_\mathrm{max}$ & Response \\
\hline
CH$_3$OH 6.7 GHz & $-67.25$ & 57747--60183 & 25 & 0.012 (0.008--0.018) & $7.1\,(6.0$--$9.6)\times10^{-8}$ & near maser limit\\
                 & $-70.25$ & 57747--59906 & 22 & 0.016 (0.013--0.031) & $8.0\,(6.1$--$20)\times10^{-7}$ & near maser limit\\
\hline
OH 6.035 GHz LCP & $-68.25$ & 58754--60136 & 14 & 0.015 (0.007--0.017) & $2.1\,(1.4$--$2.4)\times10^{-8}$ & near maser limit\\
                 & $-70.75$ & 58588--59583 & 10 & 0.006 (0.004--0.007) & $2.9\,(2.7$--$3.1)\times10^{-9}$ & near maser limit\\
\hline
OH 6.035 GHz RCP & $-68.25$ & 58744--60128 & 14 & 0.014 (0.007--0.015) & $6.9\,(4.4$--$8.3)\times10^{-8}$ & near maser limit\\
                 & $-70.25$ & 58301--60128 & 19 & 0.007 (0.001--0.015) & $2.9\,(2.6$--$3.2)\times10^{-9}$ & near maser limit\\
\hline
\end{tabular}
\end{table*}

\clearpage
\bibliographystyle{elsarticle-harv}
\bibliography{ref}

\end{document}